\pdfoutput=1
\documentclass[final,5p,times]{elsarticle}

\usepackage{amsmath}
\usepackage{amssymb}
\usepackage{amsthm}
\usepackage{booktabs}
\usepackage{graphicx}
\usepackage{stfloats}     

\graphicspath{{figures/}}
\newcommand{\model}[1]{\texttt{#1}}
\makeatletter\AtBeginDocument{\setlength{\@fptop}{0pt}\setlength{\@fpbot}{0pt plus 1fil}}\makeatother

\newtheorem{assumption}{Assumption}
\newtheorem{proposition}{Proposition}

\theoremstyle{remark}
\newtheorem{remark}{Remark}

\journal{Energy and AI}

\begin{document}

\begin{frontmatter}

\title{Context in Periods, Not Steps: Training-Free Detrending for Zero-Shot
Foundation Models in Solar and Load Forecasting}

\author[iut]{Sakib Mahtab Khandaker\corref{cor}}
\ead{sakibmahtab@iut-dhaka.edu}
\author[iut]{Kayes Bin Yousuf}
\ead{kayesbin.yousuf01@gmail.com}
\author[iut]{Ashik Ahmed}
\ead{ashik123@iut-dhaka.edu}
\cortext[cor]{Corresponding author.}
\affiliation[iut]{organization={Department of Electrical and Electronic
Engineering, Islamic University of Technology},
            city={Gazipur}, country={Bangladesh}}

\begin{abstract}
Power systems increasingly need forecasts for newly commissioned solar plants and meters with little
history, the cold-start setting where zero-shot time-series foundation models are attractive
because they require no per-series training. Their accuracy on periodic energy signals has been uneven
and unexplained; we explain it and turn it into usable tools.
The explanation is a period-counting argument: by a classical averaging bound, the error of a
calendar-agnostic forecaster is governed by the number of periods its context spans, not its length in
time steps, falling inversely with the period count; four foundation models' raw error follows this
rate wherever a model lacks the relevant periodicity. Two usable results follow. First, context for zero-shot forecasting must be counted in
periods, not steps: a benchmark holding the step count constant does not hold information constant and
can invert model rankings. Second, an a-priori diagnostic predicts from raw accuracy alone which models
benefit from the envelope, matching the outcome on 86\% of cases. The
remedy it points to, detrending by the known envelope (a clear-sky index for solar, a calendar profile
for load), is a deliberately simple, already-known transform that nonetheless cuts short-context
three-hour error by 27--46\% across two energy domains and gives sharper, strictly non-negative
probabilistic forecasts at short operational horizons, robust across eight climatic clusters. A decomposition into an envelope term the detrend removes and an adaptation gap that only
training closes tells operators when a training-free forecast suffices. For zero-shot energy
forecasting, context is counted in periods, not steps.
\end{abstract}


\end{frontmatter}

\section{Introduction}\label{sec:intro}
Pretrained time-series foundation models (TSFMs) are trained once on large and diverse corpora and
then forecast in a zero-shot setting from a context window alone, without task-specific fitting
\citep{chronosbolt2024,timesfm2024,moirai2_2025,tirex2025}. The appeal for applied forecasting is
direct: a single model that performs well without per-series estimation would remove the cost of
fitting and maintaining a bespoke model for every series, which is decisive in domains where series
are added continually with little history, such as newly commissioned energy assets. Longarini et al.\ \citep{coldstartpv2026} address this cold-start PV setting by
priming foundation models with physics-informed synthetic histories; we instead leave the model
untouched and supply the missing periodic structure analytically through a known-envelope detrend, with
a period-counting account of why it is needed. Recent studies report these models to be competitive with dataset-specific
methods on several tasks \citep{fets2026,cleanenergyreview2025,tsfmload2024}. On real periodic
signals, however, their reported accuracy is uneven, and the reasons have not been established
\citep{tsfmaudit2026}. On solar photovoltaic (PV) power at a standard 24-hour context, for instance,
one model appears to reach a strong persistence baseline at a 3-hour horizon while three others fall well
short; whether this reflects genuine differences in capability, or an artifact of how the forecast
is posed, is unclear.

This paper argues that it is largely the latter, and that a single, domain-general principle explains
it. Many signals of practical interest are strongly periodic: they factor into a deterministic
periodic envelope set by an exogenous clock and a stochastic residual carrying the aperiodic
variation. PV power follows a diurnal envelope set by the sun; electricity load follows a
daily-and-weekly calendar envelope set by human activity \citep{inman2013,antonanzas2016}. Our
central claim is that \emph{the accuracy of a zero-shot forecaster on such a signal is governed not
by the length of its context in time steps but by the number of periods that context spans}. A
one-day window of a diurnal signal is a single period regardless of the sampling rate; a
calendar-agnostic model, carrying no explicit notion of the clock, must infer the envelope from the
context, and a single period gives it only one noisy look at each phase of the cycle.

We make the argument precise and then decompose it. Section~\ref{sec:theory} proves, under stated
assumptions, that the envelope-estimation error of an idealised calendar-agnostic predictor decays with
the number of periods and is independent of the step count. The argument is a classical
averaging bound applied to this setting; \emph{the contribution is not that bound but its consequences
for zero-shot forecasting, a benchmarking principle and an a-priori diagnostic, and not the remedy it
points to.} The remedy is a deliberately simple, already-known transform, detrending by the known
envelope, which removes the error at any context length: the clear-sky index in solar \citep{ineichen2002,clearskyindex2022} and calendar
detrending in load \citep{hyndman2021} are long established, and deseasonalising before fitting is well
documented to help \emph{trained} neural forecasters \citep{nelson1999,zhangqi2005}. What has not been
recognised is \emph{why} a zero-shot foundation model needs this structure and \emph{when}: the benefit
is not incidental but the empirical signature predicted by the period-counting bound of
Proposition~\ref{prop:periods}, largest at a single period and predictable in advance from raw accuracy
alone, so the transform can be applied by principle rather than by trial.

The theory also isolates what the detrend does \emph{not} fix. After the envelope is supplied
exactly, a residual forecasting problem remains, and its difficulty is an intrinsic property of the
residual, not of context length. This gives a clean separation of zero-shot error into two orthogonal
parts: an \emph{envelope term}, closed by the detrend or, more slowly, by additional periods of
context, and an \emph{adaptation gap}, the distance between what a forecaster that fits the residual
can achieve and what a zero-shot forecaster that effectively persists it does achieve. This separation
is itself useful: it says which part of the error the detrend (or more context) removes and which part
requires training, and we quantify both, with a lightly trained model realising the adaptation gap that
the zero-shot setting leaves on the table.

We test the account in the three-part manner that a general forecasting claim invites. A
contamination-free synthetic control (Section~\ref{sec:synth}), on data no model has seen, confirms
the period-counting law in its cleanest form: the raw error cliff aligns at a fixed number of
periods, not steps. Two real energy domains (Section~\ref{sec:real}) then confirm that the mechanism
survives contact with messy data and is not specific to any one envelope: solar PV, with an
astronomical clear-sky envelope, and electricity load, with an estimated calendar envelope. In both,
the detrend cuts short-context error by roughly a quarter to a half at a single period and its
benefit fades as the context lengthens, and on solar PV a trained autoregression beats persistence by
16--19\% while the zero-shot models show no significant improvement over it.

The contributions are as follows.
\begin{enumerate}
\item A benchmarking principle for zero-shot forecasting, with its explanation. By a classical averaging
bound, the accuracy of a calendar-agnostic model is governed by the number of periods its context spans,
not its length in steps (Proposition~\ref{prop:periods}), and the error curves of four foundation models
follow this $1/n_p$ rate. The consequence is methodological: a benchmark that holds the step count
constant is not holding information constant and can invert model rankings, so zero-shot context should
be reported in periods of the dominant cycle.
\item An inexpensive, a-priori diagnostic (the periodicity-starvation index $S$, Eq.~\ref{eq:sindex})
that predicts, from raw accuracy alone and before any envelope is built, which models benefit from the
remedy; it matches the measured outcome on 86\% of model-site points.
\item The remedy the account points to, applied by principle rather than by trial: detrending by the known
envelope, the clear-sky index for solar and a calendar profile for load, recovers baseline accuracy at
short context, cutting 3-hour error by 27--46\% across four recent models on both solar PV and
electricity load.
\item A clean decomposition that tells operators when training is worth it. Zero-shot error separates
into an \emph{envelope term} the detrend removes and an \emph{adaptation gap} that only training closes;
a lightly trained model realises that gap (16--19\% on solar) while the detrended zero-shot models do
not, locating the boundary between what a training-free zero-shot forecast delivers and what training
adds (Proposition~\ref{prop:detrend}).
\item Operational relevance across a synthetic control and two real energy domains: a sensitivity
analysis shows the detrend needs only an approximately correct envelope, and at the 15-minute and
1-hour horizons that drive dispatch and ramping the detrended models supply sharper, non-negative
probabilistic forecasts than probabilistic persistence.
\end{enumerate}

\section{Theory}\label{sec:theory}
We formalise the periodicity principle, prove that the envelope-estimation error of a
calendar-agnostic predictor is governed by the number of periods, show that a known-envelope detrend
removes it, and separate the residual problem that remains.

\subsection{Setup and assumptions}\label{sec:setup-th}
Let $x_t$ be a real-valued signal observed at integer steps $t$.

\begin{assumption}[Multiplicative periodic structure]\label{as:struct}
$x_t = E_t\,r_t$, where $E_t>0$ is a deterministic \emph{envelope} that is periodic with integer
period $\tau$, $E_{t+\tau}=E_t$, and $r_t$ is a weakly stationary \emph{residual} process,
independent of the phase of the cycle, with mean $\mathbb{E}[r_t]=\mu$ and finite autocovariance
$\gamma(k)=\operatorname{Cov}(r_t,r_{t+k})$; in particular $\operatorname{Var}(r_t)=\sigma_r^2<\infty$.
\end{assumption}

The envelope carries the deterministic seasonality and the residual carries the aperiodic variation.
The phase of step $t$ is $\phi(t)=t \bmod \tau \in\{0,\dots,\tau-1\}$; $E_t$ depends on $t$ only
through $\phi(t)$. A context window of $L$ steps ending at origin $t_0$ therefore spans
\begin{equation}
n_p = L/\tau
\end{equation}
periods, and contains exactly $\lfloor n_p\rfloor$ full observations of each phase.

\begin{assumption}[Calendar-agnostic zero-shot predictor]\label{as:agnostic}
The forecaster maps the context window $x_{t_0-L+1:t_0}$ to a forecast without access to the envelope
$E$: it is not given the clear-sky or calendar profile and must recover any envelope structure from the
observed values alone. Its parameters are fixed in advance and are not adapted to the target series.
The period $\tau$ is fixed by the sampling grid and may be known; what the forecaster lacks is $E$.
\end{assumption}

Assumption~\ref{as:agnostic} is the formal content of ``zero-shot and periodicity-blind.'' A model
that carried an explicit calendar, or that had internalised the exact envelope of this signal during
pretraining, would violate it; we return to this in Section~\ref{sec:disc} and use it to interpret
the one model in our experiments that behaves as if calendar-aware.

\subsection{Context is counted in periods}\label{sec:prop1}
Consider forecasting $x_{t_0+h}$ at horizon $h$. Because $E_{t_0+h}$ is deterministic, any predictor
that respects the multiplicative structure must combine an estimate of the envelope value at the
target phase, $\widehat{E}_{t_0+h}$, with a forecast of the residual, $\widehat{r}_{t_0+h}$, as
$\widehat{x}_{t_0+h}=\widehat{E}_{t_0+h}\,\widehat{r}_{t_0+h}$. Under Assumption~\ref{as:agnostic} the
predictor does not know $E_{t_0+h}$ and must estimate it from the context.

\begin{assumption}[Short-memory residual]\label{as:short}
The same-phase residual subsequence $\{r_{t+j\tau}\}_{j\in\mathbb{Z}}$ has summable autocovariances,
$\sum_{j\in\mathbb{Z}}|\gamma(j\tau)|<\infty$, and positive long-run variance
$S:=\sum_{j\in\mathbb{Z}}\gamma(j\tau)\in(0,\infty)$.
\end{assumption}

\begin{proposition}[Envelope estimation scales with periods, not steps]\label{prop:periods}
Let Assumptions~\ref{as:struct}--\ref{as:short} hold, and estimate the target envelope value
$E_{t_0+h}$ from the context by a linear rule $\widehat{E}_{t_0+h}=\sum_{t\in\mathcal{C}}w_t\,x_t$ that
is unbiased for every envelope admissible under Assumption~\ref{as:struct}. Here $\mu$ is a known
scalar normalization: only the product $E_t\mu$ is identified under Assumption~\ref{as:struct}, so we
fix the scale by taking $\mu$ known (equivalently $\mu=1$), a single constant and not the envelope
profile $E$, which remains unknown under Assumption~\ref{as:agnostic}. Then
\begin{enumerate}
\item[(i)] any such rule places weight only on the $m=\lfloor n_p\rfloor$ context steps sharing the
target phase $\phi(t_0+h)$; and
\item[(ii)] the minimum-variance such rule attains
\begin{equation}
\min_{w}\ \mathbb{E}\!\left[\big(\widehat{E}_{t_0+h}-E_{t_0+h}\big)^2\right]
=\frac{E_{t_0+h}^2}{\mu^2}\,\frac{S}{m}\,\big(1+o(1)\big),\quad m\to\infty.
\end{equation}
\end{enumerate}
The error decreases as $1/m=1/\lfloor n_p\rfloor$ in the number of periods; the step count $\tau$ enters
only through the constant $S$, not through this rate of decay.
\end{proposition}

\begin{proof}
\emph{(i)} Write $\varphi:=\phi(t_0+h)$ for the target phase. A context step $t$ at phase
$\phi(t)=\psi$ has $\mathbb{E}[x_t]=E_{\psi}\mu$ by Assumption~\ref{as:struct}, so the estimator is
unbiased iff $\mu\sum_{\psi}(\sum_{t:\phi(t)=\psi}w_t)E_{\psi}=E_{\varphi}$, the sum running over
phases $\psi$.
Under Assumption~\ref{as:agnostic} the weights cannot depend on $E$, so this identity must hold for
every admissible envelope; since the phase values $\{E_{\psi}\}$ may be varied independently
(Assumption~\ref{as:struct} constrains only positivity and periodicity), matching coefficients forces
$\sum_{t:\phi(t)=\psi}w_t=0$ for every $\psi\neq\varphi$ and $\mu\sum_{t:\phi(t)=\varphi}w_t=1$. A
calendar-agnostic linear unbiased rule therefore uses only same-phase steps, of which the context
contains exactly $m=\lfloor n_p\rfloor$.

\emph{(ii)} Index the same-phase steps by $t_j=t_0+h-j\tau$, $j=1,\dots,m$, and write
$\widehat{E}_{t_0+h}=\sum_{j=1}^{m}a_j\,x_{t_j}$ with $\sum_j a_j=1/\mu$ from~(i). Because $E$ is
$\tau$-periodic, $x_{t_j}=E_{t_0+h}\,r_{t_j}$, so
$\widehat{E}_{t_0+h}=E_{t_0+h}\sum_j a_j r_{t_j}$, which is unbiased
($\mathbb{E}[\widehat{E}_{t_0+h}]=E_{t_0+h}\,\mu\sum_j a_j=E_{t_0+h}$) with variance
$\operatorname{Var}(\widehat{E}_{t_0+h})=E_{t_0+h}^2\,a^{\top}\Gamma\,a$, where
$\Gamma_{ij}=\gamma\big((i-j)\tau\big)$ is the covariance matrix of the same-phase residuals.
Writing $G:=\mathbf{1}^{\top}\Gamma^{-1}\mathbf{1}$ and minimising $a^{\top}\Gamma a$ subject to
$\mathbf{1}^{\top}a=1/\mu$ (Aitken's theorem) yields the best linear unbiased estimator with minimum
variance $\mu^{-2}G^{-1}$, hence $\min_w\operatorname{Var}(\widehat{E}_{t_0+h})=(E_{t_0+h}^2/\mu^2)G^{-1}$.
Under Assumption~\ref{as:short} the same-phase residual has a spectral density continuous and positive
at the origin, so its best linear unbiased mean estimator is asymptotically efficient and
$G^{-1}=(S/m)(1+o(1))$ as $m\to\infty$ \citep[\S7]{brockwell1991}, with $S=\sum_j\gamma(j\tau)$. Since
$\widehat{E}_{t_0+h}$ is unbiased its
mean-square error equals its variance, giving the stated expression; the scaling is $1/m$ with
$m=\lfloor n_p\rfloor$, independent of how finely each period is sampled.
\end{proof}

The mathematical content is classical: Proposition~\ref{prop:periods} is a specialization of the
standard result that the variance of a sample mean of a short-memory stationary sequence decays as its
long-run variance over the sample size \citep{brockwell1991}. The forecasting point is the
identification of that sample size: for a calendar-agnostic model it is the number of periods, not the
number of steps. Proposition~\ref{prop:periods} is thus the precise sense in which a fixed number of
steps is not a fixed quantity of information: at a finer sampling rate the same window holds more steps
$L$ but the same number of periods $n_p$, and the rate at which envelope accuracy improves is governed
by $n_p$, not by $L$. A benchmark that holds steps constant across signals with different periods can
therefore mistake period-starvation for weakness.

Proposition~\ref{prop:periods} concerns an idealised linear, unbiased estimator, not a foundation
model. Whether real zero-shot models behave as it describes is an empirical question; Sections
\ref{sec:synth}--\ref{sec:real} test it by checking whether their error follows the predicted rate.

The bound is asymptotic in $m$, but the argument yields an exact finite-sample statement:
the minimum-variance rule has error exactly
$(E_{t_0+h}^2/\mu^2)\,(\mathbf{1}^{\top}\Gamma^{-1}\mathbf{1})^{-1}$ for any $m\ge1$, and the
$(S/m)(1+o(1))$ form is its large-$m$ limit; with same-phase-independent residuals it is exactly
$E_{t_0+h}^2\sigma_r^2/(\mu^2 m)$ at every $m$. The constant $S$, the long-run variance of the
same-phase residual, has a direct reading: envelope estimation is hard precisely when the residual is
persistent from one period to the next at a fixed phase, since positively correlated same-phase
observations carry less independent information about the envelope than their count suggests. A
white-noise residual gives $S=\sigma_r^2$; a persistent one inflates $S$ and slows the approach to the
floor, while leaving the $1/n_p$ rate intact.

\subsection{The detrend removes the envelope term}\label{sec:prop2}
Suppose now the envelope $E$ is \emph{known} for all $t$, including over the horizon. This is the
practically important case: the clock that generates $E$ is exogenous, so $E_{t_0+h}$ is available at
the origin. Define the detrended forecast: form the residual $r_t=x_t/E_t$ on the context, forecast it
with the same predictor to obtain $\widehat r_{t_0+h}$, and reconstruct
$\widehat x^{\mathrm{det}}_{t_0+h}=E_{t_0+h}\,\widehat r_{t_0+h}$.

\begin{proposition}[The known-envelope detrend removes the envelope term at any context length]\label{prop:detrend}
Under Assumption~\ref{as:struct} with $E$ known, the detrended forecast has mean-square error
\begin{equation}
\mathbb{E}\!\left[\big(x_{t_0+h}-\widehat x^{\mathrm{det}}_{t_0+h}\big)^2\right]
= E_{t_0+h}^2\;\mathbb{E}\!\left[\big(r_{t_0+h}-\widehat r_{t_0+h}\big)^2\right],
\end{equation}
which contains no envelope-estimation term and is independent of $n_p$. In particular, comparing with
the raw forecast of Proposition~\ref{prop:periods}, the raw-minus-detrended error gap equals the
envelope-estimation term, which is $\Theta(1/n_p)$: it is largest at a single period and vanishes as
the context spans many periods.
\end{proposition}

\begin{proof}
The envelope value at the target enters $\widehat x^{\mathrm{det}}$ as the known constant $E_{t_0+h}$,
so its estimation error is zero for every $t_0$ and every $n_p$. Factoring it out,
$x_{t_0+h}-\widehat x^{\mathrm{det}}_{t_0+h}=E_{t_0+h}(r_{t_0+h}-\widehat r_{t_0+h})$, and squaring and
taking expectations gives the displayed identity. The residual-forecast error on the right does not
involve $E$ and, by the stationarity of $r$ (Assumption~\ref{as:struct}), does not depend on the
absolute origin or on $n_p$ beyond the residual predictor's own context needs, which are $O(1)$
periods. Subtracting from the raw error, whose envelope term is $\Theta(1/n_p)$ by
Proposition~\ref{prop:periods}, yields the stated gap.
\end{proof}

Propositions~\ref{prop:periods} and~\ref{prop:detrend} together predict the empirical signature we
test throughout: a raw-signal error that falls steeply as the context grows from one period and
flattens within a few, a detrended error that is low and nearly flat at all context lengths, and a
gap between them that is concentrated at short context.

\begin{remark}[Beyond multiplicative, stationary structure]\label{rem:general}
The multiplicative form is chosen for the two energy signals studied, but the period-counting
mechanism does not depend on it. For an additive envelope, $x_t=E_t+r_t$, the same-phase observations
$x_{t_0+h-j\tau}=E_{t_0+h}+r_{t_0+h-j\tau}$ are again unbiased looks at $E_{t_0+h}$ with additive noise,
so the identical averaging argument gives an envelope-estimation error of $S/m=S/\lfloor n_p\rfloor$
and a detrend that subtracts rather than divides; the $1/n_p$ rate is unchanged. If the residual is
slowly non-stationary the argument holds locally, with $m$ replaced by the effective number of periods
over which the envelope shape is stable. What the mechanism does require is a dominant periodic
component whose phase is fixed and whose envelope is (or can be) known; interacting or multiple
incommensurate seasonalities enter only through a larger effective $\tau$ and a correspondingly larger
context needed to reach a given $n_p$.
\end{remark}

\subsection{The residual problem and the adaptation gap}\label{sec:prop3}
Proposition~\ref{prop:detrend} reduces forecasting $x$ to forecasting the residual $r$. The difficulty
of that problem is intrinsic to $r$ and is where a foundation model can, in principle, still add value.
The minimum-mean-square residual forecast is the conditional mean $\mathbb{E}[r_{t_0+h}\mid r_{\le t_0}]$
\citep{brockwell1991}, and its error is bounded below by the $h$-step innovation variance of $r$,
\begin{equation}
\mathbb{E}\!\left[\big(r_{t_0+h}-\widehat r_{t_0+h}\big)^2\right]\;\ge\;\sigma^2_{h},\qquad
\sigma^2_{h}=\operatorname{Var}\!\big(r_{t_0+h}-\mathbb{E}[r_{t_0+h}\mid r_{\le t_0}]\big).
\end{equation}
Persistence of the residual, $\widehat r_{t_0+h}=r_{t_0}$, has error $\sigma^2_{\mathrm{SP},h}
=\mathbb{E}[(r_{t_0+h}-r_{t_0})^2]\ge\sigma^2_h$, with equality only when the residual increments are a
martingale difference; in general persistence is an \emph{upper}, not a lower, operating point,
exceeding $\sigma^2_h$ whenever $r$ carries exploitable short-horizon dynamics. We define the
\emph{adaptation gap} as the recoverable distance between them,
\begin{equation}
\Delta_h \;:=\; \sigma^2_{\mathrm{SP},h}-\sigma^2_h \;\ge\;0 ,
\label{eq:adapgap}
\end{equation}
the reducible part of the residual error that lies between persistence and the intrinsic
predictability limit $\sigma^2_h$ of \citet{dieboldkilian2001}. A forecaster that \emph{adapts} to the
residual dynamics can realise part of $\Delta_h$; a zero-shot forecaster that effectively persists the
residual realises none of it. The adaptation gap is orthogonal to the envelope term: neither the
detrend nor additional periods of context reduce it, because both act on the envelope, and only
fitting the residual does.
This motivates measuring zero-shot performance against both persistence and a lightly trained residual
model. If a trained model beats persistence on the same series where the zero-shot model does not
surpass it, then $\Delta_h>0$ is realisable and persistence bounds the zero-shot model by an adaptation
limit, not by an intrinsic information ceiling. Section~\ref{sec:res-sp} reports exactly this. The practical
implication is developed there and in Section~\ref{sec:disc}: the residual value of a zero-shot model
shows up not in beating persistence on point error but in the predictive distribution.

Two points of scope should be stated plainly. First, Proposition~\ref{prop:detrend} assumes the
envelope $E$ is known exactly; for solar the clear-sky envelope is a deterministic astronomical model,
but for load it is estimated from history, which introduces a second error term $E-\widehat E$ that is
separable from and additional to the envelope-estimation term of Proposition~\ref{prop:periods}. This
term is a smooth low-dimensional climatology estimated from many periods, so it is small relative to
the per-origin envelope term the detrend removes; the load experiments, in which the estimated-envelope
benefit matches the exact-envelope benefit on solar, bear this out directly. Second, the propositions
characterise an idealised linear, unbiased, calendar-agnostic estimator, not a transformer. They are
not a proof about foundation models; they are a falsifiable account of how such models should behave
\emph{if} Assumption~\ref{as:agnostic} holds for them, and Section~\ref{sec:real} tests that account
against the models' measured error curves rather than assuming it.

\section{The periodic-envelope framework and estimators}\label{sec:framework}
We now instantiate the framework of Section~\ref{sec:theory} for evaluation. Table~\ref{tab:framework}
summarises how its abstract quantities map onto the three settings we study; the remainder of this
section defines the transform, the two real-world envelopes, the baselines, the metrics, and the
diagnostic.

\begin{table*}[tbp]\centering
\caption{The periodic-envelope framework across the three settings. Each column instantiates the same
quantities of Section~\ref{sec:theory}; only the envelope differs.}\label{tab:framework}
\begin{tabular}{@{}llll@{}}
\toprule
Quantity & Synthetic control & Solar PV & Electricity load \\
\midrule
Signal $x$        & $y=\mathrm{env}_P\cdot r$ & PV power $P$ & load $L$ \\
Envelope $E$      & known periodic $\mathrm{env}_P$ & clear-sky irradiance $C$ & calendar mean load \\
Origin of $E$     & specified & astronomy (\model{pvlib}) & climatology (history) \\
Status of $E$     & known (exact) & model-derived (physics) & estimated (history) \\
Residual $r$      & smooth bounded & clear-sky index $k=P/C$ & $r=L/E$ \\
Period $\tau$     & $P$ (swept) & $96$ (15-min day) & $24$ (hourly day) \\
Baseline          & persistence & smart persistence & calendar persistence \\
\bottomrule
\end{tabular}
\end{table*}

\subsection{The detrend and its two envelopes}\label{sec:detrend}
\begin{figure*}[tbp]\centering
\includegraphics[width=.86\linewidth]{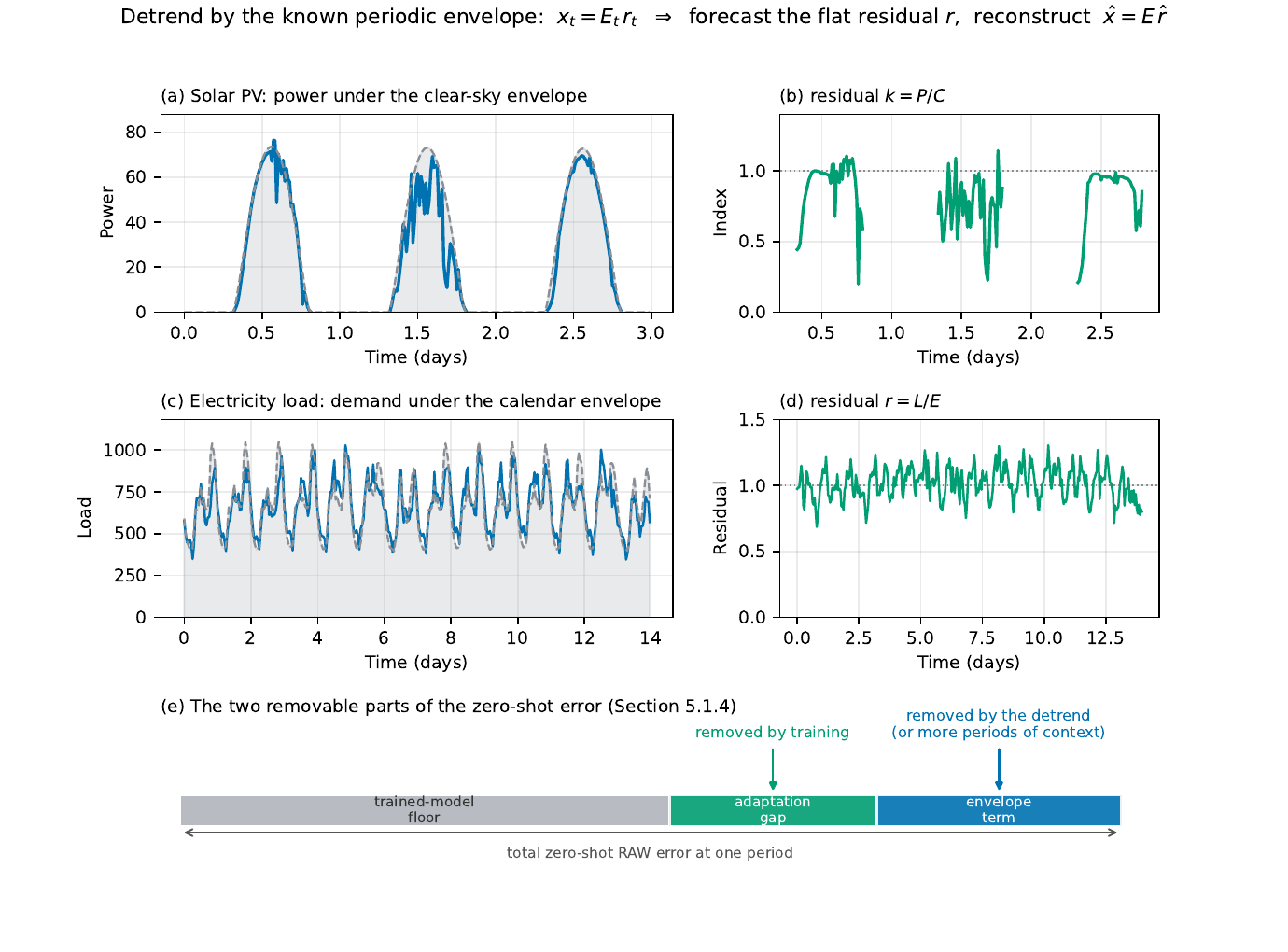}
\caption{The periodic-envelope detrend across two energy domains. Each signal factors as
$x_t=E_t r_t$: the raw signal (blue) sits under its known periodic envelope (dashed), and dividing by
the envelope leaves a comparatively flat, near-unit residual (green) that the model forecasts and that
is rescaled by the known future envelope. \emph{(a,b):} solar PV with the astronomical clear-sky
envelope; the residual is the clear-sky index $k=P/C$. \emph{(c,d):} electricity load with the
calendar envelope estimated from history; the residual is $r=L/E$. \emph{(e):} the resulting
decomposition of the zero-shot error, previewed here and quantified in Section~\ref{sec:res-sp}: an
\emph{envelope term} removed by the detrend or by more periods of context, an \emph{adaptation gap}
removed only by training, and the residual error a trained model reaches.}\label{fig:concept}
\end{figure*}

Following Section~\ref{sec:prop2}, we contrast forecasting the raw signal (RAW) with forecasting the
detrended residual and reconstructing by the known future envelope (DET),
\begin{equation}
\widehat r_{t_0+h}=f_\theta\!\left(r_{t_0-L+1:t_0}\right),\qquad
\widehat x^{\mathrm{det}}_{t_0+h}=E_{t_0+h}\,\max\!\left(\widehat r_{t_0+h},0\right),
\end{equation}
where the clip enforces non-negativity at no cost since $E_{t_0+h}\ge0$. The clip applies to PV, where
power cannot be negative; for load, whose residual is not sign-constrained, it is inactive (equivalently
omitted), and the load reconstruction is simply $\widehat x^{\mathrm{det}}_{t_0+h}=E_{t_0+h}\widehat r_{t_0+h}$.
The future envelope value
$E_{t_0+h}$ in the reconstruction is available at forecast time $t_0$: a deterministic function of the
timestamp (specified for the synthetic control, clear-sky from solar geometry for PV) or a climatology
fit on a disjoint training block (load). The detrend thus introduces no look-ahead; only $\widehat r$
is forecast from data. For \emph{solar}, the envelope
is the modelled clear-sky irradiance $C_t$ from the Ineichen--Perez model \citep{ineichen2002} in
\model{pvlib} \citep{pvlib}, a deterministic function of solar geometry; each plant's capacity and
orientation enter through the index $k_t=P_t/C_t$ rather than through $C_t$, so $C_t$ is common to all
arrays at a site and is not scaled per plant. The index is the classical clear-sky index
$k_t=P_t/C_t$ \citep{clearskyindex2022}, defined on daylight steps (solar zenith $<90^\circ$) with
$C_t\ge20$\,W\,m$^{-2}$; night and sub-floor steps, where the division is unstable, are set to missing
and excluded from all metrics, and $k_t>1$ (cloud-edge enhancement) is left unclipped
(Fig.~\ref{fig:concept}). For \emph{load}, the envelope is the
climatological mean load in the calendar slot of step $t$ (hour-of-day $\times$ day-of-week),
estimated once from a held-out training block, and the residual is the calendar-adjusted load
$r_t=L_t/E_t$ \citep{hyndman2021}. The two envelopes play the identical role of
Assumption~\ref{as:struct} but differ in epistemic status (Table~\ref{tab:framework}): the solar
envelope is model-derived with no data-estimation error, so Proposition~\ref{prop:detrend} holds
cleanly, whereas the load envelope is estimated from finite history and carries its own error, leaving
a residual term whose size and graceful degradation is quantified in Section~\ref{sec:res-envsens}.

\subsection{Foundation models}\label{sec:models}
We evaluate four recent zero-shot TSFMs spanning the main architectural families
(Table~\ref{tbl:models}): Chronos-Bolt \citep{chronosbolt2024}, a patched transformer regressing
quantiles directly; TimesFM~2.5 \citep{timesfm2024}, a decoder-only patched transformer pretrained on
order $10^{11}$ points; Moirai~2.0 \citep{moirai2_2025}, a decoder-only model with multi-token
quantile prediction; and TiRex \citep{tirex2025}, an xLSTM backbone with strong in-context learning.
We use the publicly released checkpoints \texttt{chronos-bolt-base} ($\approx$205M parameters),
\texttt{timesfm-2.5-200m}, \texttt{moirai-2.0-R-small}, and \texttt{TiRex} (NX-AI). All are applied
strictly zero-shot: parameters are frozen and no series-specific fitting is performed,
matching Assumption~\ref{as:agnostic}. Each model is run in a RAW mode (forecasting the raw signal)
and a detrended mode on identical origins, so the comparison isolates the detrend while holding the
model fixed. Throughout, the detrended mode is labelled CSI in the solar results (it forecasts the
clear-sky index $k=P/C$) and DET in the load results (it forecasts the calendar residual $r=L/E$);
CSI and DET are the same operation applied to the two envelopes. The tabular-prior model
TabPFN-TS \citep{tabpfnts2025} completes the design space but is excluded here, its per-window
featurisation cost being prohibitive at our rolling-origin scale.

\begin{table}[htbp]\centering
\caption{Zero-shot foundation models evaluated. All are applied without task-specific
training.}\label{tbl:models}
\begin{tabular}{@{}lll@{}}
\toprule
Model & Backbone / design & Output \\
\midrule
Chronos-Bolt & Patched transformer      & Quantiles \\
TimesFM~2.5  & Decoder-only transformer & Point, quantiles \\
Moirai~2.0   & Decoder-only, multi-token & Quantiles \\
TiRex        & xLSTM, in-context        & Quantiles \\
\bottomrule
\end{tabular}
\end{table}

The four models are a snapshot of a fast-moving field and are used here as instances of the principle,
not as the object of study; the specific one-period ranking will date as models are retrained, but the
period-counting law and the detrend response are properties of the forecasting problem and should
persist across model generations. The evaluation settings common to all experiments are collected in
Table~\ref{tab:setup}.

\begin{table}[htbp]\centering
\caption{Principal evaluation settings. Solar horizons are in 15-min steps, load horizons in hourly
steps; context is swept in periods of the dominant cycle (the load calendar envelope is weekly, 168
hour-of-week slots; context is counted in daily periods, see Section~\ref{sec:data-load}). Origin counts are for the shared-origin
sweeps; the point-estimate and covariate subsets use fewer origins, disclosed in the relevant
tables.}\label{tab:setup}
\begin{tabular}{@{}ll@{}}
\toprule
Setting & Value \\
\midrule
Context sweep & $n_p\in\{1,2,3,5,7\}$ periods \\
Period $\tau$ & 96 (solar, 15-min), 24 (load, hourly) \\
Horizons & 15\,min, 1\,h, 3\,h (solar); 1, 2, 3\,h (load) \\
Origins/series & 150 (Chronos, TiRex); 40 (TimesFM, Moirai) \\
Quantile levels & $q\in\{0.1,\dots,0.9\}$ \\
Aggregation & per-series median; Wilcoxon; cluster sign test \\
Models & Chronos-Bolt, TimesFM~2.5, Moirai~2.0, TiRex \\
\bottomrule
\end{tabular}
\end{table}

\subsection{Baselines}\label{sec:sp}
The skill reference is persistence \emph{of the residual}: hold the residual at its last observed
value and rescale by the known future envelope, $\widehat x^{\mathrm{SP}}_{t_0+h}=E_{t_0+h}\,r_{t_0}$.
For PV this is smart persistence on the clear-sky index, the standard solar skill reference
\citep{skillmeta2022}; for load it is calendar-adjusted persistence. It uses exactly the envelope
information available to the detrended forecaster, differing only in that it persists $r$ rather than
forecasting it, so it isolates the value a model adds over trivial persistence. We take persistence,
rather than a trained forecaster, as the primary skill reference precisely because it holds the
envelope fixed and so isolates residual-forecasting skill from envelope skill; a trained model is
introduced separately below, to measure the gap it can open. Motivated by
Section~\ref{sec:prop3}, we also fit a lightly trained residual model to locate the adaptation gap: a
per-series linear autoregression that predicts the $h$-step-ahead residual from its eight most recent
same-signal lags, with coefficients estimated by ordinary least squares on the training block only and
never on the test origins, and whose forecast is reconstructed to the observed scale by the known
envelope exactly as the detrended models are. It is deliberately minimal, a direct-multi-step linear
map with no tuning, so that any margin it shows over persistence is a lower bound on the realisable
adaptation gap $\Delta_h$ rather than an artefact of model capacity. To compare probabilistic forecasts
we define probabilistic smart persistence (SP-prob), a persistence ensemble whose median is
$\widehat x^{\mathrm{SP}}$ and whose spread is the training-set empirical distribution of the residual
forecast error at each horizon.

\subsection{Metrics}\label{sec:metrics}
Point accuracy uses the root-mean-square error (RMSE) and mean absolute error (MAE). Probabilistic
quality uses the continuous ranked probability score (CRPS) \citep{gneiting2007}, approximated by the
average pinball loss over predicted quantiles \citep{koenker1978}; the 80\% prediction-interval
coverage probability (PICP); and the Winkler interval score \citep{winkler1972}. Unless stated
otherwise a metric is computed per series and aggregated by the median, which is robust to the few
series with atypically large error; significance uses the per-series Wilcoxon signed-rank test
\citep{wilcoxon1945} and, where series are spatially clustered, a cluster-level exact sign test.

To pre-empt multiple-comparison concerns, we fix the analysis plan before reporting. The single
confirmatory comparison is RAW versus detrended at a one-period context and the 3-hour horizon, per
model and domain; all other horizons, context lengths, and the covariate and probabilistic analyses
are reported as secondary. Solar significance is asserted at the level of the eight independent weather
clusters (the appropriate unit of independence) rather than the correlated site count; the per-cluster
detrend gains are reported in full in Table~\ref{tab:cluster}, and the complete per-series
distributions, seeds and exact rolling origins are released with the code (see the data and code
availability statement) so that the aggregate claims can be audited against the raw data. Origins are
spaced hourly within each held-out test block, each with its full horizon inside the block and capped
per series at the counts in Table~\ref{tab:setup}. Forecasts are multi-step paths; a horizon such as
3\,h denotes the 3-hour-ahead step of the path, not a single isolated step or a path-cumulative score,
and every metric is reported per horizon. Because these rolling origins overlap, within-series errors
are serially correlated; we therefore reduce each series to a single per-series statistic before
testing, so the significance tests run over independent units (sites or clusters), not over correlated
origins.

\subsection{Periodicity-starvation diagnostic}\label{sec:diag}
To predict which models the detrend benefits without building an envelope, we define a
periodicity-starvation index from raw accuracy alone, the relative reduction in RAW error as the
context grows from one period to about five,
\begin{equation}
S=\frac{\mathrm{RMSE}^{\mathrm{RAW}}_{n_p=1}-\mathrm{RMSE}^{\mathrm{RAW}}_{n_p\approx5}}
{\mathrm{RMSE}^{\mathrm{RAW}}_{n_p=1}}.
\label{eq:sindex}
\end{equation}
By Proposition~\ref{prop:periods} a large $S$ marks a model whose error is dominated by the envelope
term at one period, precisely the deficiency the detrend repairs.

\section{Evidence from synthetic data}\label{sec:synth}
We first confirm the period-counting law of Proposition~\ref{prop:periods} on data no model was
trained on, where the envelope is known exactly and no confound from pretraining is possible. We build
a signal $y_t=\mathrm{env}_P(t)\cdot r_t$, where $\mathrm{env}_P$ is a known periodic envelope of
period $P$ and $r_t$ is a smooth bounded residual, and sweep the context in units of $P$ for several
values of $P$.

\begin{figure*}[tbp]\centering
\includegraphics[width=.9\linewidth]{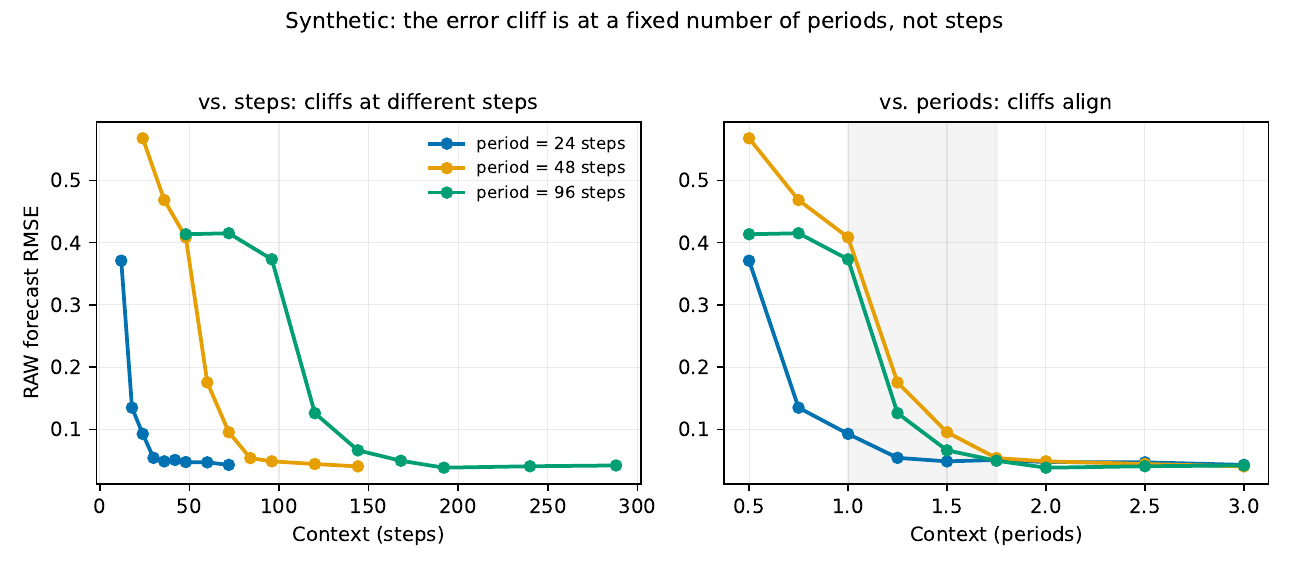}
\caption{Synthetic RAW error versus context (Chronos), for three envelope periods
$P\in\{24,48,96\}$ steps; each point is averaged over 48 uniform-phase origins and forecasts a
quarter-period ahead, so the curves are comparable across $P$. Against steps (left) the error cliffs
fall at different step counts that scale with $P$; against periods (right) they collapse onto a common
curve, dropping by about $1.5$ periods, confirming Proposition~\ref{prop:periods}: the error is
governed by the number of periods, not the step count.}\label{fig:synth}
\end{figure*}

The raw error cliff falls at a fixed number of \emph{periods}, not steps (Fig.~\ref{fig:synth}):
plotted against steps the cliffs for different $P$ are offset, whereas against periods they align at
about $1.5$ periods, exactly as Proposition~\ref{prop:periods} predicts. On this trivially learnable
envelope the detrend adds little, which is itself informative: it localises the detrend's value in the
real domains to the \emph{complexity} of the true envelope, the seasonal amplitude, hard night-time
zeros and site-specific shape that a calendar-agnostic model cannot infer from a single period, rather
than to periodicity alone.

\section{Evidence from real data}\label{sec:real}
We now confirm the account on two real energy domains with different envelopes. Solar PV
(Section~\ref{sec:res-solar}) is the primary domain, with a physical envelope and a robustness
programme across climates; electricity load (Section~\ref{sec:res-load}) is a second, independent
domain with an estimated envelope, testing that the mechanism is about periodicity rather than solar
physics.

\subsection{Solar photovoltaic power}\label{sec:res-solar}

\subsubsection{Data}\label{sec:data-solar}
The primary dataset is UNISOLAR \citep{unisolar2022}: 15-minute PV energy for 42 sites across five
La~Trobe University campuses in Victoria, Australia, over 2020--2022, with per-campus weather.
Night-time values are set to zero by a solar-geometry daylight mask and all metrics are computed over
daylight steps. The released files contain no measured irradiance, so the clear-sky envelope is
modelled with \model{pvlib}. One site is discarded for incomplete coverage, leaving 41 usable sites,
and two disjoint seasonal test blocks (Austral winter and summer) are held out. To test climate
generality we replicate on the U.S.\ NREL PVDAQ archive across three further climates: Golden,
Colorado (semi-arid, high-altitude, nine co-located arrays), Las Vegas (hot desert), and Philadelphia
(humid mid-Atlantic), each prepared identically and passed through a pre-specified functionality
screen (a valid installation's daytime power must track modelled clear sky); one Golden array and one
near-dead candidate fail and are excluded before forecasting. Because sites in a campus or research
park share weather, and cloud is common at that scale, the sites form eight independent weather
clusters (five UNISOLAR campuses plus Golden, Las Vegas, Philadelphia), used for significance testing.
Forecasts are produced at rolling origins over the held-out blocks at horizons of 15\,min, 1\,h, and
3\,h, with context swept over $n_p\in\{1,2,3,5,7\}$ periods (96--672 steps), a range within all four
models' input limits.

\subsubsection{Context is measured in periods, not steps}\label{sec:res-periods}
At a 24-hour context and 3-hour horizon the four models rank very differently: TimesFM comes close to smart
persistence while Chronos, Moirai and TiRex fall well short (Table~\ref{tab:gain}). This ordering is
not fixed. Extending the context from one diurnal period to about five reduces the raw-power error of
the three lagging models by 47\% (Chronos), 52\% (Moirai) and 34\% (TiRex), against only 4\% for
TimesFM, so that by about five periods Chronos and Moirai, the weakest at one period, overtake the
one-period leader TimesFM. The models that lag at one period are exactly those that improve most as
periods are added: they were period-starved, not incapable, precisely as Proposition~\ref{prop:periods}
predicts, so a benchmark that holds the step count constant would mistake period-starvation for weakness
and can invert the ranking.

The models do not merely follow this pattern qualitatively; their error obeys the quantitative $1/n_p$
law (Fig.~\ref{fig:law}). Fitting the median RAW error against context as $c_0+c_1/n_p$ gives a close
fit for the three period-weak models ($R^2=0.89$ Chronos, $0.97$ Moirai, $0.98$ TiRex) with a large
$1/n_p$ term, the
exact rate of Proposition~\ref{prop:periods}, whereas for the period-aware TimesFM the same fit is flat
and explains almost nothing ($R^2=0.07$, slope near zero). TimesFM is thus a built-in negative control:
the law holds for the models that lack the diurnal prior and fails, as it should, for the one that
carries it and so violates Assumption~\ref{as:agnostic}. The detrended curve, by contrast, is far
flatter, its one-to-seven-period drop (about a quarter) roughly half that of RAW (about one-half),
consistent with Proposition~\ref{prop:detrend} removing the $1/n_p$ term. The same test on load
(Section~\ref{sec:res-load}) gives $R^2=0.94$--$0.99$ for all four models, TimesFM included, because
none carries the weekly calendar prior. The models' error thus follows the law's rate, evidence for
the account beyond analogy.

\subsubsection{The detrend substitutes for context}\label{sec:res-detrend}
\begin{figure*}[tb]\centering
\includegraphics[width=\linewidth]{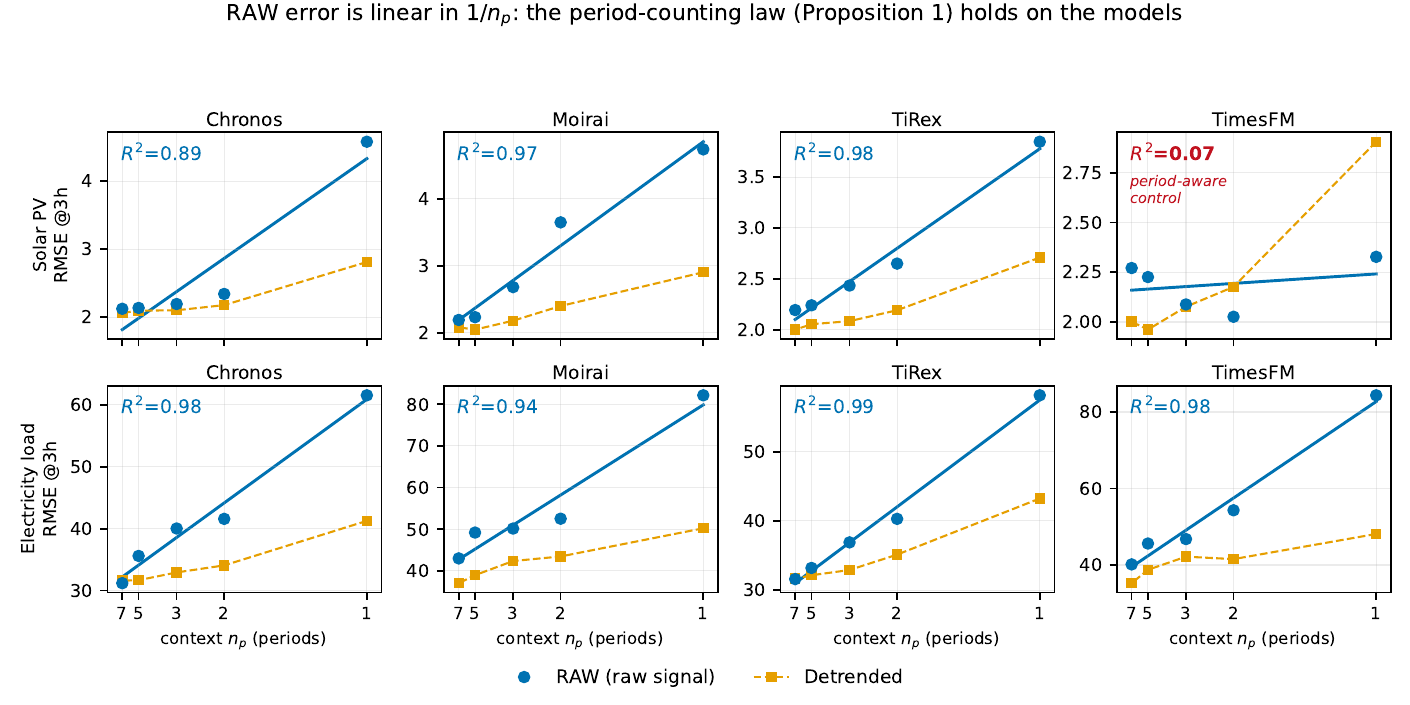}
\caption{The period-counting law holds on the models. Median RAW error at 3\,h plotted against
$1/n_p$, so Proposition~\ref{prop:periods} predicts a straight line (solid fit; $R^2$ annotated).
\emph{Top (solar PV):} the three period-weak models lie on the line ($R^2=0.89$--$0.98$) while the
period-aware TimesFM is flat ($R^2=0.07$), a built-in negative control for which the detrend even
hurts (dashed curve rising). \emph{Bottom (electricity load):} all four models obey the law
($R^2=0.94$--$0.99$), TimesFM included, as none carries the weekly prior. The detrended curve (dashed)
is far flatter throughout, consistent with Proposition~\ref{prop:detrend} removing the $1/n_p$ term.
Values are per-series medians from the shared-origin sweep (40 sites / clients).}\label{fig:law}
\end{figure*}

Forecasting the clear-sky index instead of raw power supplies the diurnal envelope analytically. At a
24-hour context and 3-hour horizon the detrend reduces error by 27--31\% for the three period-weak
models, improving 39 to 41 of the 41 sites each (Table~\ref{tab:gain}); for TimesFM it is neither
helpful nor significant ($-8\%$, Wilcoxon $p=0.19$). The benefit grows with horizon, from a few
percent at 15\,min to 27--31\% at 3\,h, where inferring the diurnal cycle matters most. It also
flattens the context-length curve (Fig.~\ref{fig:law}, dashed): the detrended curve starts well below
RAW at one period and is nearly flat, while the raw curve falls along the $1/n_p$ line; for TimesFM the
two overlap. This is the empirical signature of Propositions~\ref{prop:periods}--\ref{prop:detrend}.

\begin{table}[htbp]\centering
\caption{CSI versus RAW and smart persistence (SP) at a 24-hour context and 3-hour horizon (41
UNISOLAR sites). CSI is the detrended forecast (of the clear-sky index; the detrended mode for PV),
RAW forecasts raw power, and SP is smart persistence. RAW, CSI and SP are median per-site daylight
RMSE (kWh/15\,min); the error reduction
is the median across sites of the per-site percentage reduction of CSI over RAW and need not equal the
ratio of the columns. The three period-weak RAW models are significantly worse than SP (TimesFM, which
carries the diurnal prior, is the exception); CSI is not significantly different from SP (no CSI model
beats or trails it significantly at any horizon).}\label{tab:gain}
\begin{tabular}{@{}lcccc@{}}
\toprule
Model & RAW & CSI & SP & Error reduction \\
\midrule
Chronos & 3.80 & 2.83 & 2.62 & $+31\%$ \\
Moirai  & 4.07 & 2.63 & 2.62 & $+30\%$ \\
TiRex   & 3.62 & 2.30 & 2.62 & $+27\%$ \\
TimesFM & 2.51 & 2.59 & 2.62 & $-8\%$ \\
\bottomrule
\end{tabular}
\end{table}

The diagnostic of Eq.~\eqref{eq:sindex} separates the models in advance: Chronos, Moirai and TiRex
have high $S$ (34--52\%) and large detrend gains, whereas TimesFM sits at $S\approx4\%$ with no
benefit. Across all model-site points $S$ predicts the detrend benefit (Spearman $\rho=0.46$,
$p=1\times10^{-9}$); a rule that applies the detrend only when $S>15\%$ matches the measured outcome on
86\% of points. Since $S$ and the benefit are two readings of the same period-weakness, this is an
inexpensive decision heuristic rather than an independent validation.

\subsubsection{The two removable parts: envelope term and adaptation gap}\label{sec:res-sp}
\begin{figure}[tb]\centering
\includegraphics[width=\columnwidth]{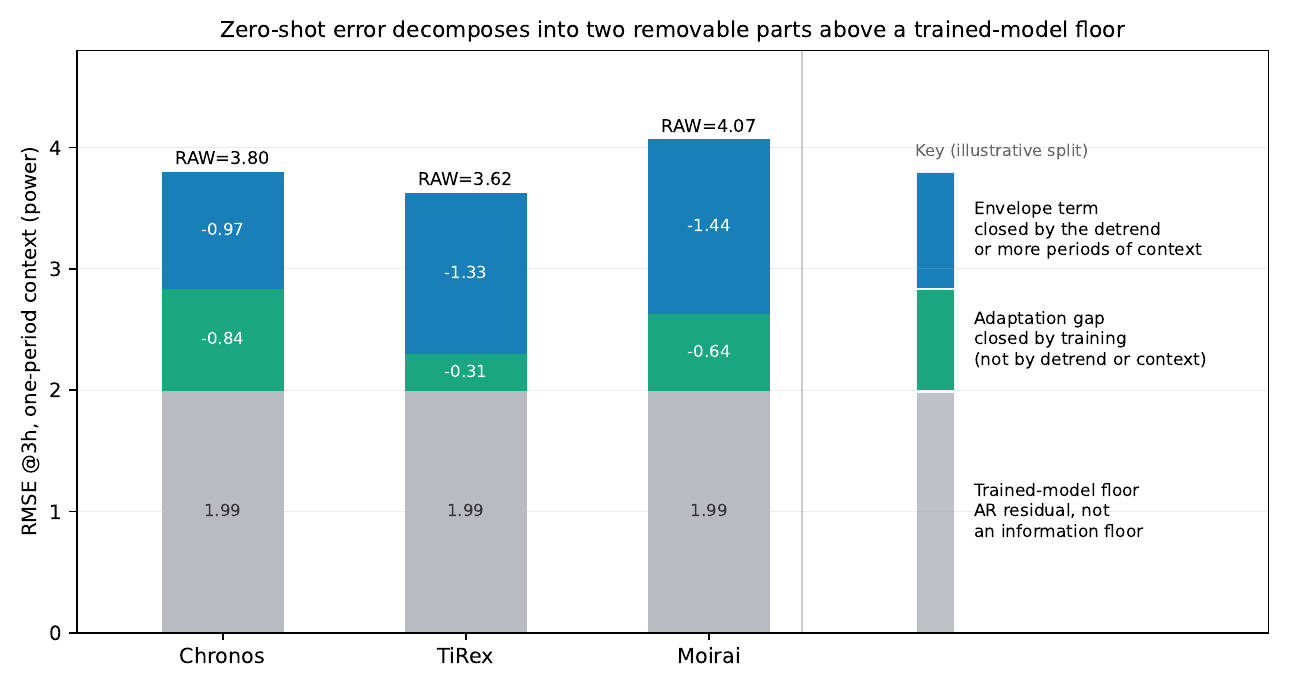}
\caption{The zero-shot error decomposes into two removable parts above the level a trained model
reaches (matched origins, one-period context, 3\,h). The envelope term (blue, RAW$-$DET) is removed by
the detrend or by more periods of context; the adaptation gap (green, DET$-$AR) is removed only by
training; the trained-model floor (grey, AR) is a specific trained model's residual error, not an
information-theoretic floor. Shown for the three period-weak models (TimesFM is period-aware and
carries no envelope term, so it is excluded); the three parts sum to RAW by construction, so the
empirical content is the size of each part. The models differ in the split, Moirai carrying the
largest envelope term and TiRex the smallest adaptation gap, but the structure and the $\approx$1.99
AR level are shared.}\label{fig:decomp}
\end{figure}

We read the zero-shot error through an empirical, operational decomposition. At a one-period context
three matched-origin error levels, the RAW model, the detrended model (DET), and a lightly trained AR,
define as successive differences an \emph{envelope term} (RAW$-$DET), removed by the detrend or by more
context, an \emph{adaptation gap} (DET$-$AR), removed only by fitting the residual, and the AR level;
by construction these sum to RAW (Fig.~\ref{fig:decomp}). The additivity is definitional; what is
empirical is the size of each part, that the envelope term is large and detrend-removable and that a
trained model opens a real gap below persistence. The AR level is a specific trained model's residual
error, not an information-theoretic floor.

\begin{figure*}[tb]\centering
\includegraphics[width=\linewidth]{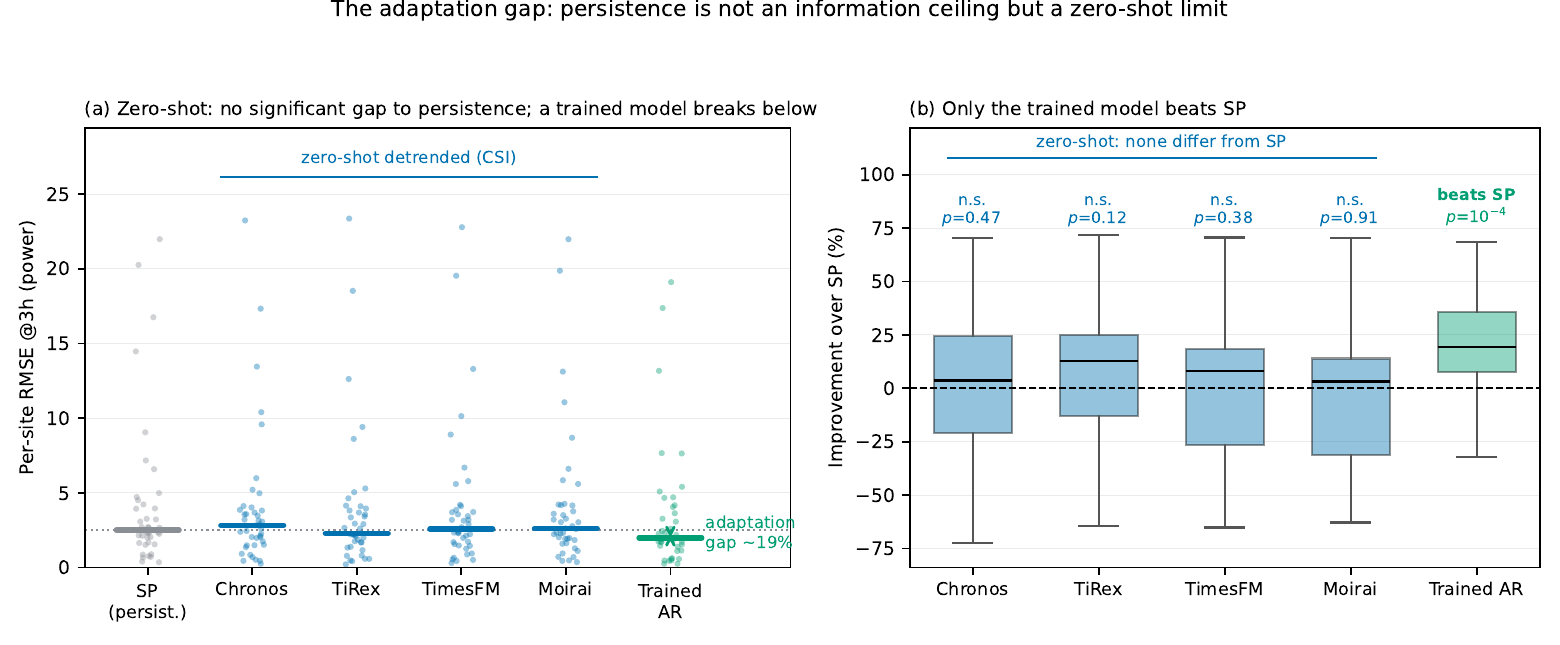}
\caption{The adaptation gap (matched exact origins, 3\,h, power space). \emph{(a)} Per-site RMSE: the
four zero-shot detrended models (Chronos, TiRex, TimesFM, Moirai) sit at the smart-persistence level,
while a lightly trained autoregression breaks about 19\% below it. \emph{(b)} Per-site improvement over
SP: no zero-shot model differs significantly from SP (Wilcoxon $p=0.47$/$0.12$/$0.38$/$0.91$, all non-significant), whereas
the trained AR beats it ($p=1\times10^{-4}$). Persistence is thus an adaptation limit specific to the
zero-shot setting, not an information ceiling. The matched-origin SP here is marginally below the
24-hour aggregate of Table~\ref{tab:gain}, which uses a larger origin sample.}\label{fig:gap}
\end{figure*}

The detrend is deliberately close to smart persistence, which persists the index and rescales by the
future envelope; the detrended forecast replaces the persistence step with a model forecast of $k$. We
test whether the model adds value over the baseline (Table~\ref{tab:gain}; 3-hour horizon, per-site
Wilcoxon over 41 sites). The three period-weak RAW models are significantly worse than SP, beating it on 3 to 7 of 41
sites; the detrend closes this deficit to non-significance, with no detrended model beating SP
significantly at any horizon and none significantly worse (Fig.~\ref{fig:gap}). The detrend closes the
envelope term but stops at persistence rather than surpassing it.

Section~\ref{sec:prop3} predicts that this non-significant difference reflects an adaptation limit, not an information ceiling,
and the prediction is testable: a forecaster that fits the residual should beat persistence on the
same origins. It does. On the exact rolling origins of Table~\ref{tab:gain}, in power space, a lightly
trained linear autoregression on the past clear-sky index, fit on the training block only, beats smart
persistence by a median 19\% per-site RMSE (34 of 41 sites, Wilcoxon $p=1\times10^{-4}$; 16\% pooled),
and beats the zero-shot detrended model by a median 20\% ($p=2\times10^{-3}$). No zero-shot model, by
contrast, beats persistence: on these matched origins the detrended Chronos, TiRex, TimesFM and Moirai
all show no significant difference from SP (Wilcoxon $p=0.47$, $0.12$, $0.38$, $0.91$; none significant), as Fig.~\ref{fig:gap} shows. This 16--19\%
margin is a realised lower bound on the adaptation gap $\Delta_h$ of Eq.~\eqref{eq:adapgap}: a part of
the residual error that lies strictly below persistence, recovered by a minimal trained map but not by
any zero-shot model. The residual therefore carries short-horizon structure that a trained model
exploits and a zero-shot model does not: persistence bounds the zero-shot models by the adaptation gap
of Section~\ref{sec:prop3}, not by an intrinsic information ceiling. We do not claim to bound the true
floor; the trained autoregression is minimal, so the gap it realises is a conservative lower estimate.

A natural objection is that exogenous covariates would push the zero-shot model past persistence. We
test this on the strongest base model, TimesFM~2.5, via its covariate head, feeding the four available
weather channels with actual future weather over the horizon (perfect foresight, an optimistic upper
bound). The covariates do not help (Table~\ref{tab:cov}): no covariate mode beats SP at any horizon,
and on raw power they are significantly worse at every horizon ($p\le0.01$), because on raw power the
covariates carry their own diurnal cycle that spuriously correlates with the power envelope, the same
periodicity confound the detrend removes. Consistent with the adaptation-gap reading, the residual
skill missing here is short-horizon cloud information that this logged weather does not contain; it
comes from satellite or sky imagery \citep{pedro2012,chu2021,paletta2022}, which a zero-shot
univariate model has no access to.

\begin{table}[htbp]\centering
\caption{Median daylight RMSE for TimesFM with weather covariates versus smart persistence (14 sites,
24-h context). Covariate modes use perfect-foresight future weather. No covariate mode beats SP at any
horizon; raw-power$+$weather is significantly worse (per-site Wilcoxon
$p\le0.01$).}\label{tab:cov}
\begin{tabular}{@{}lccc@{}}
\toprule
Mode & 15\,min & 1\,h & 3\,h \\
\midrule
Smart persistence   & 1.64 & 2.64 & 3.34 \\
CSI (no covariates) & 1.64 & 2.52 & 3.55 \\
CSI $+$ weather     & 1.64 & 3.23 & 4.04 \\
RAW $+$ weather     & 1.95 & 3.81 & 5.36 \\
\bottomrule
\end{tabular}
\end{table}

\subsubsection{A secondary benefit: sharper distributions at short horizons}\label{sec:res-prob}
Because the detrended forecast shows no significant point-error difference from persistence, its practical edge, and
the main applied value here, is in the predictive distribution, which the point baseline does not
provide (Table~\ref{tab:cal}, 3-hour horizon). On a strictly non-negative signal the RAW models place
large probability mass below zero (Chronos 31\%, TiRex 20\% of daylight forecasts); clipping the index
at zero removes every negative quantile and, since $C\ge0$, leaves the point forecast unchanged. The
detrend also lowers CRPS substantially. Against the stronger probabilistic baseline SP-prob, whose
80\% interval is near-nominal, the detrended models still win where it matters: at the 15-minute and
1-hour horizons that drive real-time dispatch and ramping the CRPS is significantly lower for all three
period-weak models (per-site Wilcoxon $p<0.05$), at matched point accuracy and with a guaranteed
non-negative distribution. At 3\,h the advantage disappears and SP-prob is competitive, and a conformal
spread recalibration \citep{romano2019,angelopoulos2023} does not recover it: at longer lead the
residual is climatological and a zero-shot univariate model has nothing further to add. This is a
practical benefit at operational horizons, but a secondary one; the point of the paper is the
decomposition above.

\begin{table*}[tbp]\centering
\caption{Probabilistic quality at 3\,h (daylight, 15 sites): CRPS, 80\% interval coverage (target
0.80), and fraction of forecasts with a negative low quantile. CSI$_\text{clip}$ lowers CRPS and
removes all negatives for the period-weak models.}\label{tab:cal}
\begin{tabular}{@{}lccc|ccc@{}}
\toprule
& \multicolumn{3}{c|}{RAW} & \multicolumn{3}{c}{CSI$_\text{clip}$} \\
Model & CRPS & PICP$_{80}$ & neg. & CRPS & PICP$_{80}$ & neg. \\
\midrule
Chronos & 4.64 & 0.52 & 0.31 & \textbf{2.93} & \textbf{0.69} & \textbf{0} \\
TiRex   & 3.94 & 0.70 & 0.20 & \textbf{2.77} & \textbf{0.78} & \textbf{0} \\
TimesFM & 2.59 & 0.78 & 0    & 3.07 & 0.55 & 0 \\
\bottomrule
\end{tabular}
\end{table*}

\subsubsection{Robustness across climates}\label{sec:res-gen}
The account holds beyond the primary sites. On the independent Golden, Colorado arrays (semi-arid,
high-altitude) the detrend benefit replicates at full magnitude: the three period-weak models improve
by 27--48\% at a 24-hour context (per-array $p\le0.016$), while TimesFM is again significantly harmed.
Because sites are spatially clustered, we test at the appropriate unit of independence by aggregating
to the weather cluster and examining the sign of the benefit across the eight independent climates
(Table~\ref{tab:cluster}). The period-weak models reduce error in all eight (Chronos and TiRex, exact
two-sided sign test $p=0.008$; Moirai, on the six clusters where it was run, $p=0.031$), while TimesFM
improves in none ($p=0.008$). The mechanism thus withstands the pseudo-replication critique: it helps
in every independent climate we can construct.

\begin{table*}[tbp]\centering
\caption{CSI median error reduction (\%) per independent-climate cluster (3\,h, 24-h context; positive
$=$ CSI reduces error). Five UNISOLAR campuses (C1--C5) and three NREL PVDAQ climates; Moirai runs on
UNISOLAR$+$Golden only. Chronos and TiRex reduce error in all eight clusters (sign-test $p=0.008$);
TimesFM improves in none.}\label{tab:cluster}
\setlength{\tabcolsep}{4pt}
\begin{tabular}{@{}lccccccccc@{}}
\toprule
Model & C1 & C2 & C3 & C4 & C5 & Golden & Vegas & Philly & \# impr. \\
\midrule
Chronos & $+33$ & $+20$ & $+21$ & $+39$ & $+42$ & $+48$ & $+55$ & $+34$ & 8/8 \\
Moirai  & $+29$ & $+30$ & $+32$ & $+26$ & $+57$ & $+37$ & --   & --   & 6/6 \\
TiRex   & $+24$ & $+39$ & $+29$ & $+32$ & $+32$ & $+27$ & $+32$ & $+15$ & 8/8 \\
TimesFM & $-7$  & $-22$ & $-27$ & $-94$ & $-5$  & $-57$ & $-15$ & $-14$ & 0/8 \\
\bottomrule
\end{tabular}
\end{table*}

\subsection{Electricity load}\label{sec:res-load}
If the mechanism is about periodicity rather than solar physics, the same detrend should help on any
strongly periodic signal with a known envelope. We test this on electricity load, replacing the
clear-sky envelope with a calendar envelope.

\subsubsection{Data}\label{sec:data-load}
We use the public multi-client electricity-load dataset \citep{uci_electricity}: hourly consumption
(kWh per hour) for 321 clients over 2012--2014, of which we retain the 40 clients with complete
coverage over the period and a mean load above a small floor (discarding near-zero and intermittent
meters); load RMSE below is reported in these kWh units. The calendar envelope is the mean load in each hour-of-week slot ($24\times7$),
estimated on 2012--2013, and the residual is $r_t=L_t/E_t$; winter (Jan--Feb) and summer (Jul--Aug)
blocks of 2014 are held out, so the envelope is never fit on test data. The calendar envelope is
weekly (168 hour-of-week slots), so the signal's fundamental period is $168$\,h; we count context in
daily periods ($\tau=24$), as the daily cycle dominates and drives the raw model's context-hunger
(confirmed by the near-perfect $1/n_p$ fit, Fig.~\ref{fig:law}). Proposition~\ref{prop:periods} is
invariant to this choice: a different period rescales the constant $S$ but not the $1/n_p$ rate, since
$\tau$ enters only through $m=\lfloor n_p\rfloor$. The detrend instead uses the full weekly envelope,
removing both daily and weekly structure. Horizons are 1, 2 and 3\,h. Because ``electricity'' benchmarks may appear in TSFM pretraining
corpora, this is in one respect a conservative test: memorised periodicity would help the raw model and
so work against the detrend showing a benefit. The argument has limits, though: it bounds only the
direction of the benefit, not the absolute accuracy of the zero-shot models, which contamination could
still flatter, and it assumes leakage acts as memorised periodicity rather than as memorised series,
which need not work against the detrend. Because pretraining corpora are opaque and contamination in
forecasting foundation models is hard to rule out \citep{tsfmaudit2026}, we do not rest on it, relying
instead on the contamination-free synthetic control (Section~\ref{sec:synth}).

\subsubsection{Results}\label{sec:res-load-r}
The account transfers cleanly to all four models (Fig.~\ref{fig:law}, bottom row;
Table~\ref{tab:loadgain}): for every model the raw error is steeply context-hungry, falling along the
$1/n_p$ line, while the detrended curve starts far lower and is nearly flat, and at a single period the
detrend cuts 3-hour error by 27--46\% (all $p<10^{-8}$,
37--40 of 40 clients) and CRPS by 21--45\% (all $p<10^{-10}$), the curves converging by about seven
periods (one weekly cycle, the point at which each hour-of-week slot has been observed at least once),
exactly as on PV. The interval forecasts improve in step: the detrend lowers the 80\% Winkler
score by 17--50\% across models and horizons while keeping coverage near the nominal level (PICP
$0.72$--$0.85$, most models within $0.02$ of $0.80$ at 3\,h). On load, where the residual is not
floored at zero, the detrended intervals are therefore both sharper and calibrated, in contrast to the
sharpness-without-per-level-calibration the non-negativity clip induces on PV.

A reference against standard statistical benchmarks confirms that the detrend, not the foundation
model alone, is what makes these forecasters competitive. On the same clients, test-month origins, and
3-hour horizon, the detrended Chronos forecast (median per-client RMSE $41.3$) improves on the daily
and weekly seasonal-naive baselines ($52.3$ and $49.8$), the standard reference methods for a seasonal
series, and on calendar-adjusted persistence ($45.2$), while the raw model ($61.6$) trails all three.
The raw foundation model is thus worse than a one-line seasonal-naive rule, and the detrend is what
lifts it past the dedicated seasonal baselines.

We also compare against per-series \emph{trained} statistical forecasters, evaluated by rolling
cross-validation over 2014 (AutoETS, AutoTheta; median 3-hour RMSE $33.9$ and $60.5$, against $38.9$
for weekly seasonal-naive on the same evaluation). Because these trained baselines use a different
evaluation window from the test-month origins above, we compare each method to the seasonal-naive
benchmark that both evaluations share: the zero-shot detrended TSFM beats seasonal-naive by about
$17\%$, while the trained AutoETS beats it by about $13\%$. The training-free detrended forecaster is
therefore competitive with a per-series-trained exponential-smoothing model, and where a trained model
does edge ahead it does so by realising the residual structure of the adaptation gap
(Eq.~\ref{eq:adapgap}) that a zero-shot model leaves untouched; the value of the zero-shot setting is
that it needs no per-series training at all.

The load domain also turns the account into a falsifiable prediction that then holds, through a natural
experiment on a single model. Assumption~\ref{as:agnostic} and Proposition~\ref{prop:detrend} imply
that the detrend should help a model on exactly those periodicities it has \emph{not} internalised,
and not on those it has; the benefit should track the model, signal by signal, not the model's overall
quality. TimesFM is the sharpest case. On solar it carries the diurnal prior, the detrend does not help
it, and its RAW error does not follow the $1/n_p$ law ($R^2=0.07$); on load it is among the most
improved (44\% point, 45\% CRPS at one period) and its RAW error does follow the law ($R^2=0.98$),
because it has not internalised the \emph{weekly} calendar cycle. Moirai, likewise carrying a diurnal
but not a weekly prior, behaves identically ($+46\%$). The same model is thus period-aware for the
solar daily cycle and period-blind for the load weekly cycle, and the detrend helps exactly in the
second case, precisely as predicted. This is the cleanest available evidence that the mechanism is
about a model's blindness to the specific signal's periodicity, not the model's identity or overall
quality. We read this as evidence, not proof: TimesFM's imperviousness on solar is equally consistent
with an alternative we cannot exclude, that PV series like ours lay in its pretraining corpus, so it
forecasts the raw signal by memorisation rather than an internalised diurnal prior. Either way the
detrend's value is unchanged: it helps on the periodicities a model does not already handle.

\begin{table}[htbp]\centering
\caption{Electricity load: detrend benefit at a one-period (24-hour) context and 3-hour horizon (40
clients). RAW and DET are median per-client RMSE; reductions are the median per-client percentage
reduction (positive $=$ detrend better). Both point and CRPS reductions are highly significant
(per-client Wilcoxon).}\label{tab:loadgain}
\begin{tabular}{@{}lcccc@{}}
\toprule
Model & RAW & DET & Point reduction & CRPS reduction \\
\midrule
Chronos & 61.6 & 41.3 & $+29\%$ & $+21\%$ \\
Moirai  & 82.2 & 50.2 & $+46\%$ & $+42\%$ \\
TiRex   & 58.2 & 43.2 & $+27\%$ & $+23\%$ \\
TimesFM & 84.4 & 48.1 & $+44\%$ & $+45\%$ \\
\bottomrule
\end{tabular}
\end{table}

\subsubsection{Sensitivity to the estimated envelope}\label{sec:res-envsens}
\begin{figure*}[tb]\centering
\includegraphics[width=\linewidth]{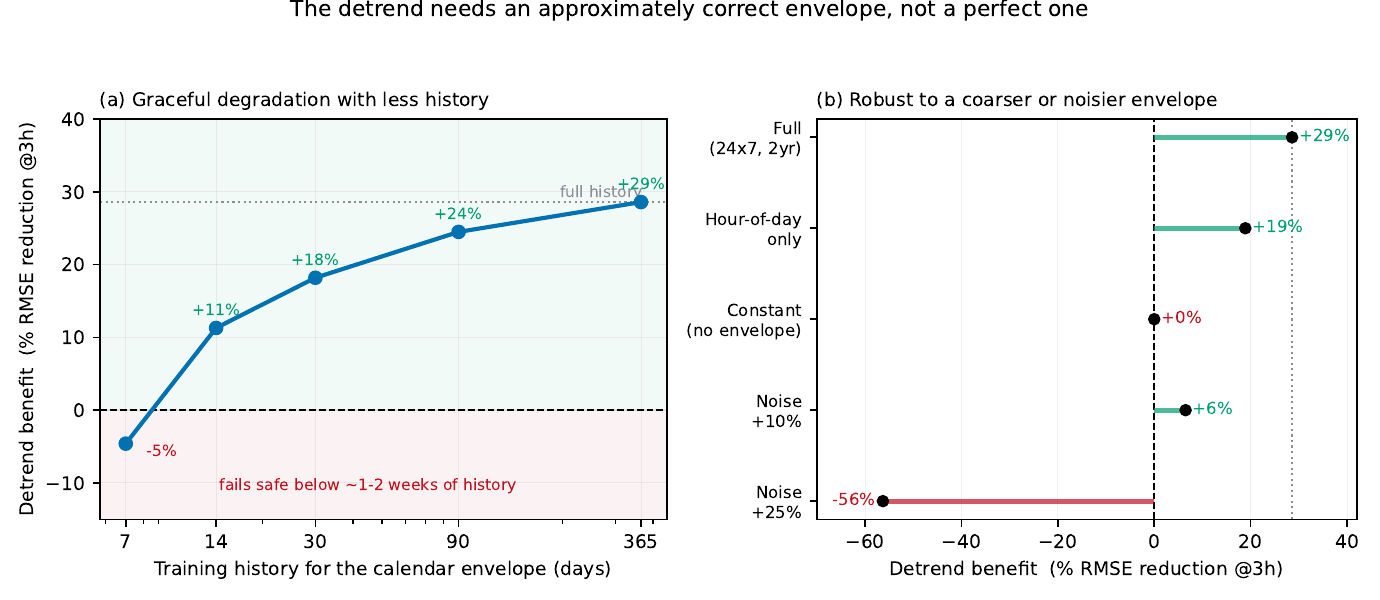}
\caption{The detrend needs an approximately correct envelope, not a perfect one (load, Chronos,
one-period context, 3\,h, fixed origins). \emph{(a)} Benefit versus the training history used to
estimate the calendar envelope: it degrades gracefully and fails safe, crossing zero only below about
one to two weeks of history. \emph{(b)} Benefit under a coarser or noisier envelope: a weekday-blind
hour-of-day envelope keeps two-thirds of the benefit and a constant envelope recovers exactly the raw
model, while a grossly wrong envelope ($25\%$ multiplicative noise) reverses it. The estimated-envelope
error term is therefore small wherever a sensible climatology is available.}\label{fig:envsens}
\end{figure*}

Proposition~\ref{prop:detrend} assumes the envelope is known exactly. This holds for the synthetic and
solar settings, where the envelope is specified or model-derived, but load is the one setting whose
envelope is estimated from history (Table~\ref{tab:framework}), which Section~\ref{sec:prop3} noted
introduces a separable second error term.
We test how large that term is by deliberately degrading the calendar envelope and re-measuring the
Chronos detrend benefit at a one-period context and 3-hour horizon, holding the forecast origins fixed
(Fig.~\ref{fig:envsens}). The benefit is robust to substantial degradation: it is unchanged with a
full year of history, retains most of its value with only one month ($+18\%$) and two-thirds with a
weekday-blind, hour-of-day-only envelope ($+19\%$), and degrades gracefully as history shrinks further.
It collapses only when the envelope is genuinely poor, at a single week of history (one sample per
calendar slot, $-5\%$) or under $25\%$ multiplicative noise ($-56\%$); a constant envelope recovers
exactly the raw model, as it must. The estimated-envelope error term is therefore small in the regime
where any sensible climatology is available, and the detrend degrades to the raw model rather than
failing catastrophically as the envelope worsens. This bridges the known-envelope theory to the
estimated-envelope practice: the transform needs an approximately correct envelope, not a perfect one.

\section{Discussion}\label{sec:disc}
The theory and evidence together reframe how zero-shot forecasters should be evaluated on periodic
signals. Because a calendar-agnostic model carries no explicit clock, the effective difficulty of a
task depends not on the nominal length of the context but on how many periods of the dominant
seasonality it contains (Proposition~\ref{prop:periods}); a context of a fixed number of steps is not
a fixed quantity of information across sampling rates or seasonal structures. A benchmark that holds
steps constant and concludes a model is weak may simply be observing that it was starved of periods,
and the resulting ranking can invert once the context is lengthened. As zero-shot forecasters
proliferate, evaluations that do not control for the number of periods risk systematically misleading
model orderings.

The decomposition into an envelope term and an adaptation gap clarifies what each intervention can do.
The detrend, and additional periods of context, act only on the envelope term; they cannot close the
adaptation gap, which is a property of the residual and is closed only by fitting it. This is why the
detrended zero-shot models show no significant improvement over persistence, while a lightly trained
autoregression does pass it: persistence is an upper operating point on the residual error, not the
lower bound, and the zero-shot models sit at that operating point because they do not adapt to the
residual. Reporting their failure to surpass persistence as an ``informational ceiling'' would therefore be
wrong; it is an adaptation limit specific to the zero-shot setting. The residual value these models
do add appears not in the point forecast but in the predictive distribution, where the detrended
forecast is sharper and non-negative at the short horizons that drive operations.

A model's response to the detrend is itself a readout of how much of a signal's periodic structure it
has internalised (or memorised from pretraining), and thus of the extent to which Assumption~\ref{as:agnostic} holds for that model
and signal. This is seen most sharply in TimesFM, which is untouched by the detrend on solar PV yet is
the model most improved by it on electricity load: it carries the daily solar cycle but not the weekly
calendar cycle. The benefit tracks blindness to the specific signal's periodicity, not model identity.
Because the argument applies to any signal with a known periodic envelope, the principle is not
specific to solar; we confirm it on two energy domains with different envelopes and, free of
contamination, on the synthetic control.

Several limitations bound these claims. The theory assumes a multiplicative envelope and a stationary
residual (Assumption~\ref{as:struct}); signals with additive or interacting seasonality, or a
non-stationary residual, are outside its scope, though the empirical detrend can be adapted to them.
Proposition~\ref{prop:periods} moreover concerns an idealised linear, unbiased estimator, not a
transformer; the models' agreement with its $1/n_p$ rate is empirical, not a theorem about them. The
detrend presumes an accurate envelope model, solved for PV by \model{pvlib} and for load by a calendar
climatology, but not guaranteed in every domain; and ``training-free'' here means no gradient training,
not no data: the load envelope is a climatology estimated from about two years of history, and its
benefit thins below one to two weeks of history (Fig.~\ref{fig:envsens}), so the method is
training-free but not history-free. The propositions bound the envelope term but characterise the
residual term only through its innovation variance; a full theory of the adaptation gap for specific
model classes is future work. The probabilistic gain is in sharpness, not calibration: the clipped
detrend lowers CRPS and removes negative quantiles but under-covers per level, so a post-hoc
recalibration is needed where nominal coverage is required. Solar evaluation is confined to daylight
steps, where forecasting is non-trivial; night power is structurally near zero and is excluded, so the
reported solar skill concerns the daytime problem, not the full 24-hour clock. Our baselines
(persistence, seasonal-naive, a trained autoregression, and per-series exponential smoothing) are the
standard references for a seasonal series; we do not compare against bespoke deep forecasters or other
TSFM families such as TabPFN-TS, which is left to future work. Finally, because many sites are spatially
clustered, the solar significance claims rest on the eight-cluster analysis rather than the raw site
count, and with only eight independent units the cluster-level tests have correspondingly limited
power.

The practical implications are concrete. Context supplied to a zero-shot model should be reported and
reasoned about in periods of the dominant seasonality, not in raw steps. Where a model is
period-starved, a detrend by the known envelope is a training-free, one-line remedy that recovers
baseline accuracy, and the periodicity-starvation index identifies in advance which models will
benefit. This also clarifies when a foundation model is the right tool. Where a series has usable
history, a one-line trained autoregression is simpler and about 19\% more accurate on solar point error
and should be preferred; the zero-shot models earn their place in the complementary regime, a newly
commissioned asset with little history, a need for calibrated non-negative predictive distributions
rather than point forecasts, or an operational setting where maintaining a bespoke model for every one
of thousands of assets is impractical, and the detrend is what makes the zero-shot option viable there.
And where operators need uncertainty, the detrended models supply non-negative predictive
distributions with lower CRPS than probabilistic persistence at the short horizons where reserve and
ramp decisions are made. Closing the adaptation gap without abandoning the zero-shot setting, for
example by light per-series adaptation of the residual model, is the natural next step.

\section{Conclusions}\label{sec:conclusion}
We have given a theory of zero-shot forecasting on periodic signals and tested it across theory,
synthetic data, and two real energy domains. The accuracy of a calendar-agnostic model is governed by
the number of periods in its context, not its length in steps, and a detrend by the known periodic
envelope injects that structure analytically and removes the resulting error at any context length. A
second, independent limit remains in the residual: persistence attains only an upper bound on it, so a
forecaster that adapts to the residual surpasses persistence while a zero-shot one that does not shows
no significant gain over it. This separates zero-shot error into an envelope term, closed by the detrend or slowly by
context, and an adaptation gap, closed only by training. A contamination-free synthetic control
confirms the period-counting law exactly; on solar PV and electricity load the detrend cuts
short-context error by roughly a quarter to a half at a single period and its benefit fades as the
context spans more periods; and on solar PV a lightly trained autoregression beats smart persistence by
16--19\% while the zero-shot models show no significant improvement over it. The same model can be period-aware for one signal
and blind to another, and the detrend helps exactly when it is blind. For zero-shot foundation models
on periodic signals, context is best counted in periods, not steps, and a known-envelope detrend is a
simple, general way to supply it.

\section*{CRediT authorship contribution statement}
\textbf{Sakib Mahtab Khandaker:} Conceptualization, Methodology, Software, Formal analysis,
Investigation, Data curation, Visualization, Writing -- original draft. \textbf{Kayes Bin Yousuf:}
Software, Validation, Investigation, Writing -- review \& editing. \textbf{Ashik Ahmed:}
Conceptualization, Supervision, Writing -- review \& editing.

\section*{Funding}
This research did not receive any specific grant from funding agencies in the public, commercial, or
not-for-profit sectors.

\section*{Data and code availability}
All datasets used are public: the UNISOLAR archive \citep{unisolar2022}, the NREL PVDAQ archive, and
the multi-client electricity-load dataset \citep{uci_electricity}. The code that prepares the data,
builds the clear-sky and calendar envelopes, runs the rolling-origin sweeps, and reproduces every
table and figure will be made publicly available upon acceptance. It is accompanied by the random
seeds, the exact forecast origins, the pinned model versions, and the complete per-series and
per-cluster results underlying the aggregate claims, so the analysis can be reproduced end to end.

\section*{Declaration of competing interest}
The authors declare no competing financial interests or personal relationships that could have
influenced the work reported in this paper.

\section*{Declaration of generative AI and AI-assisted technologies in the manuscript preparation process}
During the preparation of this work the authors used Claude (Anthropic) in order to improve the language
and readability of the manuscript. After using this tool, the authors reviewed and edited the content as
needed and take full responsibility for the content of the publication.

\setlength{\bibsep}{0pt plus 0.3ex}
\renewcommand{\bibfont}{\footnotesize}
\bibliographystyle{elsarticle-num-names}
\bibliography{references}

\end{document}